\documentclass[10pt,conference]{IEEEtran}
\IEEEoverridecommandlockouts

\usepackage{iftex}

\ifpdf
  \usepackage{underscore}
  \usepackage[T1]{fontenc}
\else
  \usepackage{breakurl}
\fi

\usepackage{hyperref}
\usepackage{url}

\usepackage{enumitem}
\usepackage{amsmath}

\usepackage{booktabs}
\usepackage{tabularx}
\usepackage{longtable}
\usepackage{array}
\usepackage{adjustbox}
\usepackage{makecell}
\usepackage{pdflscape}
\usepackage{balance}

\usepackage{tcolorbox}
\usepackage{xcolor}

\usepackage{graphicx}
\usepackage{subcaption}
\usepackage{caption}
\usepackage{listings}
\usepackage[table]{xcolor}
\definecolor{headerblue}{RGB}{220,230,241}
\usepackage{colortbl}

\usepackage{tikz}
\usetikzlibrary{positioning, arrows.meta}
\usepackage{balance}

\begin{document}

\title{Graph-Based Representation and Similarity Matching of C Programs with ACSL Specifications}

\author{
\IEEEauthorblockN{Arshad Beg}
\IEEEauthorblockA{
\textit{Department of Computer Science}\\
\textit{Technological University}\\
Dublin, Ireland\\
Mirza.Beg@TUDublin.ie
}
}

\maketitle

\begin{abstract}
  Reusing verification artifacts requires identifying structural and semantic similarities across programs and their specifications. In this paper, we focus on graph construction as a foundational step toward this goal. We present a pipeline that converts imperative programs and their annotations into typed, attributed graphs. Our experiments cover dataset including C with ACSL annotations. The pipeline integrates abstract syntax tree parsing with semantic embeddings derived from SentenceTransformer model. This enables the generation of graph representations that capture both structural relationships and semantic context. Our results show that consistent graph representations can be constructed across different languages and annotation styles. This work provides a practical basis for future steps in semantic enrichment and approximate graph matching for scalable verification artifact reuse.
\end{abstract}


\section{Introduction}

Reusing verification artifacts such as specifications, contracts, and proofs remains a challenging task in software verification. Although some small repositories of these artifacts exist, their reuse is still largely manual. Developers must search for relevant artifacts and adapt them to new contexts, even when similar solutions already exist. This process is difficult because artifacts often differ in syntax, abstraction level, and domain-specific vocabulary. Furthermore, syntactic similarity does not necessarily imply semantic equivalence, while artifacts expressing similar behaviour may have substantially different representations. These differences make it difficult to identify reusable verification knowledge through conventional search techniques. A long-term research vision \cite{Beg2026aLIFR} identified artifact reuse as a key problem that requires principled mechanisms for discovering semantic correspondences between artifacts. Rather than generating new artifacts, the focus is on identifying structural and semantic similarities across existing ones. This can be understood as a problem of semantic matching under partial equivalence, where only fragments of behaviour or intent may align across different implementations. Such correspondences may arise even when programs differ in their control flow, data representation, or specification structure. Identifying these relationships could reduce the effort required to develop and verify software by allowing existing verification knowledge to be located and adapted instead of recreated. However, achieving this requires representations that capture both the structural relationships within artifacts and the semantic information necessary to establish meaningful correspondences.

To address this, \cite{Beg2026aLIFR} proposed representing verification artifacts as typed, attributed graphs. In this representation, nodes capture semantic elements such as variables, predicates, transitions, and proof obligations, while edges encode relationships such as control-flow, dataflow, and logical dependencies. This abstraction allows programs, specifications, and proofs to be treated uniformly, enabling comparison across heterogeneous artifacts. By representing artifacts through their constituent elements and relationships, graph-based representations provide a means of identifying structural similarities that may not be apparent from their textual forms. The use of node and edge types also allows different classes of program and specification elements to be distinguished within a common representation. However, graph structure alone is not sufficient. Important semantic information is also embedded in identifiers, comments, and logical expressions. Such information can express the intended meaning of program elements and provide contextual knowledge that is difficult to recover through structural analysis alone. To capture this, large language models (LLMs) can be used to generate embeddings that enrich graph nodes with semantic information. These embeddings allow the system to identify similarities that are not visible at the structural level. Combining graph-based representations with learned semantic features therefore provides a promising approach to artifact matching, where structural relationships establish constraints on potential correspondences and semantic embeddings support the identification of related elements despite differences in syntax or terminology. This combination forms the basis of the broader research vision for verification artifact reuse.

\begin{figure}[t]
    \centering
    \includegraphics[width=0.98\columnwidth,keepaspectratio]{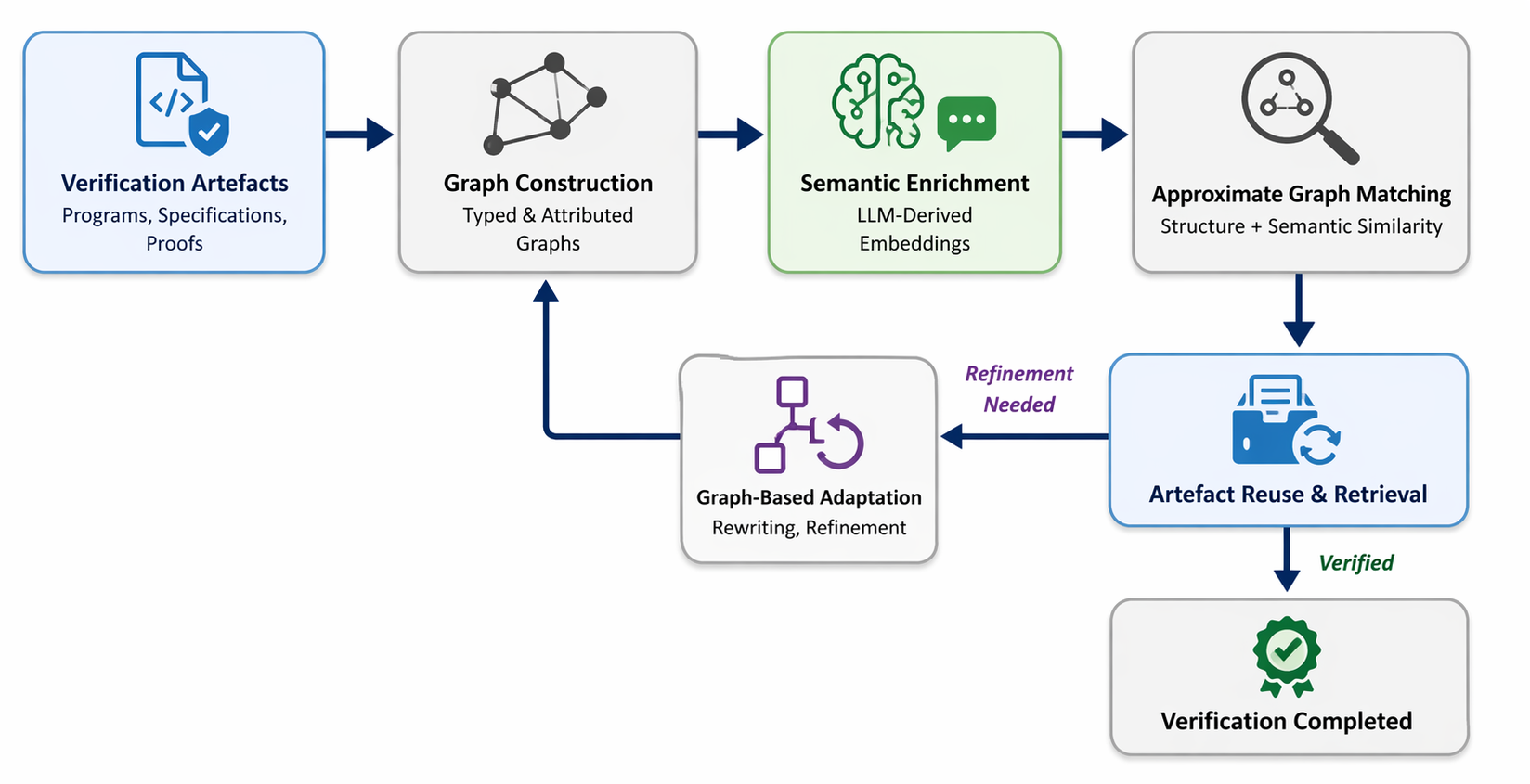}
    \caption{Workflow for verification artifact reuse via hybrid graph matching and LLM-based semantic enrichment.
    Verification artifacts are transformed into structured graphs, enriched with semantic embeddings derived from large language model (in our work, we used SentenceTransformer (all-MiniLM-L6-v2)), and matched approximately using both structural and semantic similarity. Retrieved artifacts are either directly reused to complete verification or adapted through graph-based refinement.}
    \label{fig:llm-graph-reuse-workflow}
\end{figure}

In this paper, we focus on the first stage of this broader vision: graph construction for verification artifacts. We implement and evaluate a pipeline that translates imperative programs into typed, attributed graphs, forming the foundation for subsequent semantic enrichment and matching. The pipeline focuses on C programs and their ACSL specifications, capturing relevant program structures, data usage, and specification elements within a common graph representation. This provides a structured basis for comparing verification artifacts while retaining information about program behaviour and intended correctness properties. The graph construction process is an essential step towards the broader reuse vision because the quality of subsequent matching depends on how accurately the underlying artifacts and their relationships are represented. The overall workflow, illustrated in Figure~\ref{fig:llm-graph-reuse-workflow}, outlines how graph construction integrates with LLM-based enrichment and approximate graph matching to support artifact reuse.

Within this workflow, semantic enrichment provides additional information for identifying related graph elements, while approximate matching combines structural and semantic similarity to discover potential correspondences. Retrieved artifacts may then be reused directly or adapted through graph-based refinement to accommodate differences in their target contexts. Although these later stages form part of the broader research agenda, the present study concentrates on graph construction and its role in enabling semantic matching of C verification artifacts. This provides a practical foundation for investigating how structured representations of programs and formal specifications can support more systematic and scalable reuse of verification knowledge.
\paragraph{Key Contributions.}
We list down the key contributions:
\begin{itemize}
    \item We present a unified, end-to-end pipeline for graph construction and matching of imperative programs across C programs containing ACSL annotations.
    
    \item We design and implement automated, rule-based transformations to generate specification-augmented dataset i.e. (C--ACSL).
    
    \item We develop graph construction technique that encode both program structure and formal specifications as typed, attributed graphs using AST-based and pattern-driven approaches.
    
    \item We integrate neural semantic representations using transformer-based models (SentenceTransformer) to enrich graph nodes and enable similarity-based matching.
    
    \item We demonstrate the feasibility of cross-language artifact matching through embedding-based similarity, providing a foundation for scalable verification artifact reuse.
\end{itemize}

The structure of the paper is as follows: Section \ref{sec:related_work} presents the related work. Section \ref{sec:methodology} comprises three subsections: the experimental setup, which explains dataset selection, virtual environment settings and the research workflow. Section \ref{sec:graph-construction} explains in detail the implementation of graph construction and matching for imperative programs. Section \ref{sec:conclusion} concludes the paper, with a focused subsection \ref{subsec:discussion} on lessons learned.

\section{Related Work}
\label{sec:related_work}

\cite{Beg2026aLIFR} presented a long term research agenda, named as Learning Infused Formal Reasoning (LIFR), having three dimensions: contract synthesis, verification artifact reuse and semantic foundations--and this paper addresses the second dimension. The workflow illustrated in Figure~\ref{fig:llm-graph-reuse-workflow} is a consolidated one, available in \cite{Beg2026aLIFR}. It outlines how graph construction integrates with LLM-based enrichment and approximate graph matching to support artifact reuse. 

Early work on graph-based representations of programs and specifications demonstrated the potential for reuse through structural similarity. The Aris system \cite{pitu2013aris} generated graph representations of source code combined with formal specifications, enabling the propagation of specifications to new implementations with similar structures \cite{odo2014creating}. This approach was further explored in \cite{aiyankovil2021}, where specification transfer was achieved within a single iteration for similar implementations. Graph-based similarity has also been applied beyond software artifacts. The Dr Inventor system \cite{odo2015stimulating} used graph representations to identify latent similarities between research publications, supporting the transfer of ideas across domains. However, these approaches primarily demonstrated feasibility and were not evaluated as large-scale, robust systems.

More recent work in knowledge-graph alignment and schema matching provides stronger empirical evidence for combining structural and semantic methods. Systems such as WES+pArtLink \cite{LippolisKMZJNH23} and RAG-augmented table-to-knowledge-graph alignment \cite{VandermoorteleS24} show that LLM guidance improves both coverage and precision when used alongside structural retrieval. The KG-RAG4SM system \cite{abs-2501-08686} further demonstrates that grounding LLM reasoning in retrieved graph structures reduces hallucination by constraining the search space. Similar ideas have been explored in software engineering and ontology pipelines. Code-graph–based retrieval augmented with LLMs \cite{AliNB24} shows that LLMs are effective when operating over structured representations. Likewise, ontology-driven natural-language–to–SPARQL systems \cite{TufekTJEBSH24} demonstrate how structured knowledge can guide LLM interpretation. Studies in cultural-heritage knowledge graphs \cite{vasic2025knowledge} also report that hybrid approaches combining symbolic structure with LLM-based semantics outperform purely symbolic or purely neural methods.

Graph transformation techniques are also relevant for artifact reuse. Once correspondences between artifacts are identified, adaptation is required to fit new contexts. Graph rewriting provides a formal mechanism for expressing such changes, including insertions, deletions, and refinements, while preserving semantic properties \cite{Strecker08GraphinProofAssitants}. These techniques offer a principled way to modify verification artifacts after matching. We can draw a conclusion from literature that LLMs within iterative reasoning pipelines is becoming common. Frameworks such as LangChain \cite{topsakal2023creating} and AutoGPT support retrieval-augmented generation and multi-step reasoning, often combining multiple LLMs. These systems highlight the growing importance of integrating LLMs with structured workflows. 

Our work differs from that covered in a recent survey \cite{GraziaP23} in several respects. Firstly, the queries we envisage are generally at the level of complete methods rather than smaller code snippets. Secondly, we focus on source code coupled with formal specifications, which are not generally addressed. Under the code search taxonomy in \cite{DitRGP13}, the paper represents a static code analysis operating at the statement and method levels, employing code-based queries. The authors are not aware of any other work focused on formal specifications.

\section{Methodology}
\label{sec:methodology}

\subsection{Experiment Setup}

\paragraph{\textbf{GitHub Repository}} To make our work publicly accessible, the artifacts are available at our GitHub repository: \url{anonymous-repository}.

\paragraph{\textbf{Dataset}} A benchmark comprising 156 C programs, each demonstrating varying levels of structural complexity, was used without modification from a publicly available GitHub repository \footnote{\url{https://github.com/ggranberry/intent_dataset}} originally employed for prompt engineering in \cite{Granberry2025a}. Consistent with the original design, these programs were organised into three predefined categories: (i) correct implementations, (ii) implementations showing clear differences between function variants, and (iii) implementations containing subtle differences within their function bodies. Each of the categories contain fifty-two (52) base programs. This structured categorisation supports a systematic analysis of tool behaviour across a controlled range of semantic and syntactic variations. 

\paragraph{\textbf{Development Platform}} The required experiment setup and graph construction and matching is executed within a Linux environment running on Windows Subsystem for Linux (WSL 2), hosted on a Windows 11 system equipped with an Intel Core Ultra 5 125U processor (3.60 GHz) and 32 GB of RAM (31.5 GB usable) operating under a 64-bit architecture.

\paragraph{\textbf{Virtual Environment Settings:}} To support the graph-based analysis conducted in this work, we configured an isolated Python environment using \texttt{venv}. All dependencies were installed locally within the environment, ensuring isolation from system-level packages and consistent execution across experiments. The installed libraries reside in the \texttt{site-packages} directory of the virtual environment, comprising a diverse stack including program analysis tools (i.e. \texttt{clang}), graph processing libraries (i.e. \texttt{networkx}), and machine learning frameworks (\texttt{transformers} and \texttt{scikit-learn}). Additional numerical and symbolic computation support is provided by packages such as \texttt{numpy}, \texttt{scipy}, and \texttt{sympy}. 

\subsection{Workflow}

This work follows a multi-stage pipeline designed to support graph-based representation and matching of imperative programs across C programs and specification notation i.e. ACSL. The overall workflow begins with a unified C dataset, which serves as the base artifact collection. From this dataset, language-specific and specification-augmented variant is generated, including C with ACSL annotations. 

\begin{figure}[t]
\centering
\resizebox{0.9\columnwidth}{!}{
\begin{tikzpicture}[
    node distance=0.3cm,
    every node/.style={
        draw,
        rounded corners,
        align=center,
        minimum height=1cm,
        minimum width=7cm,   
        inner sep=6pt,
        font=\small
    },
    data/.style={fill=blue!8},
    process/.style={fill=gray!10},
    model/.style={fill=green!10},
    arrow/.style={->, very thick}
]

\node[data] (cdata) {C Dataset (Base Programs)};
\node[process, below=of cdata] (gen) {ACSL Generation through Python Script};
\node[process, below=of gen] (graph) {Graph Construction: AST + Spec Injection (NetworkX)};
\node[model, below=of graph] (embed) {Semantic Encoding: SentenceTransformer};
\node[process, below=of embed] (match) {Embedding Similarity: Cosine Matching};
\node[data, below=of match] (output) {Matched artifacts: Retrieval Results};

\draw[arrow] (cdata) -- (gen);
\draw[arrow] (gen) -- (graph);
\draw[arrow] (graph) -- (embed);
\draw[arrow] (embed) -- (match);
\draw[arrow] (match) -- (output);

\end{tikzpicture}}

\caption{End-to-end workflow for graph construction and matching across C with specification-aware transformation and neural embedding-based similarity.}
\label{fig:workflow}
\end{figure}
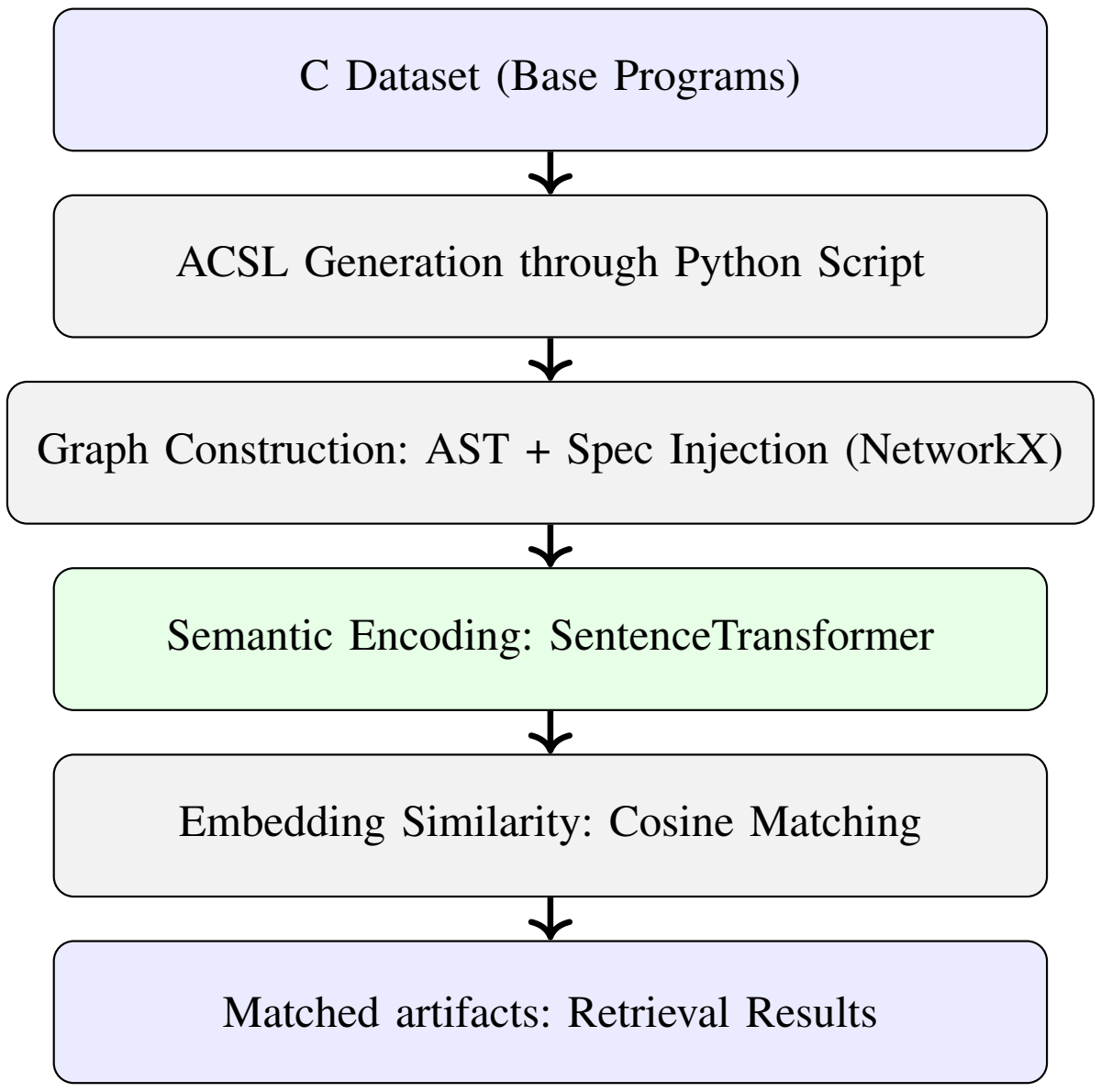

The overall workflow of the proposed approach is illustrated in Figure~\ref{fig:workflow}, which summarises the complete pipeline from dataset generation to graph-based matching. It highlights how C programs are systematically transformed into specification-augmented representation, followed by graph construction, semantic embedding, and similarity-based artifact retrieval.

Once the C dataset augmented with ACSL is constructed, each program is processed through a graph construction pipeline. This step converts source code into typed, attributed graphs using AST-based parsing technique. For imperative version of C, control-flow constructs, specifications, and program statements are encoded as nodes and edges within directed graphs using \texttt{networkx}. Specification elements in the form of ACSL contracts are explicitly injected into the graph structure, ensuring that formal semantics are preserved alongside program structure.

The next stage involves semantic enrichment and representation learning. Each constructed graph is linearised into textual form and encoded using transformer-based model i.e. SentenceTransformer. These embeddings capture both syntactic patterns and latent semantic meaning across code and specifications. The resulting vectors are stored alongside graph structures to enable unified structural-semantic analysis.

Finally, pairwise similarity computation is performed using cosine similarity over embedding spaces to enable graph matching across artifacts. This allows identification of structurally and semantically similar programs across languages and specification levels. The complete workflow supports systematic artifact comparison, retrieval, and reuse, forming the basis for scalable verification-oriented program analysis.

\section{Graph Construction and Matching}
\label{sec:graph-construction}

\subsection{ACSL annotations generation for C Programs}

A Python script to automatically augment C programs with ACSL (ANSI/ISO C Specification Language) annotations was generated through GPT-5.2, guided by a prompt (see Fig.~\ref{fig:prompt}). The resulting script (267 lines of Python code) generates ACSL specifications from input C code. At the function level, conditional return patterns are identified, producing postconditions of the form:
\[
\texttt{ensures } (C) \Rightarrow \backslash result = E_1
\]
\[
\texttt{ensures } \neg(C) \Rightarrow \backslash result = E_2
\]
where $C$ is the branch condition and $E_1$, $E_2$ are returned expressions.

\begin{figure}[h]
\centering
\begin{tcolorbox}[
    colback=gray!5,
    colframe=black,
    title=\textbf{Prompt},
    width=0.95\columnwidth,
    boxrule=0.5pt,
    arc=2pt
]
Generate a Python script that processes clean C files and produces precise ACSL annotations based on code semantics. It should analyze functions (excluding \texttt{main}), capture control flow, conditionals, loops, and data usage, and generate meaningful \texttt{requires}, \texttt{assigns}, and \texttt{ensures} clauses. It must handle compound conditions, include loop invariants, support quantified expressions for arrays, and produce valid, non-redundant annotations inserted appropriately.
\end{tcolorbox}
\caption{Prompt used to guide GPT-5.2 for ACSL annotation generation.}
\label{fig:prompt}
\end{figure}

For loop constructs (\texttt{for}, \texttt{while}, \texttt{do}), heuristic rules infer loop indices, bounds, and array accesses. Preconditions ensure valid memory access and bounds, while invariants constrain index ranges and express array properties using quantified expressions. Termination is enforced via decreasing variants. Switch-case constructs are translated into conditional postconditions linking case labels to returned values. At the \texttt{main} function, runtime assertions are inserted after function calls based on simple argument properties, providing lightweight correctness checks.

\subsection{Graph Construction for C Programs with ACSL annotations}

The graph construction and matching pipeline is implemented in Python and follows a modular, end-to-end design. It integrates standard libraries such as \texttt{os} and \texttt{json} for file handling and data storage, along with \texttt{networkx} for graph representation and \texttt{numpy} for numerical computation. For parsing source code, the pipeline uses \texttt{clang.cindex}, configured with \texttt{libclang}, to extract abstract syntax trees (ASTs) from C programs. In addition, semantic representations are generated using the \texttt{SentenceTransformer} library with the \texttt{all-MiniLM-L6-v2} model. The pipeline is structured into distinct stages: graph construction, embedding generation, and similarity-based matching, ensuring a clear separation between structural and semantic processing.

Graph construction is performed by traversing the AST produced by Clang. Each node in the AST is converted into a node in a directed graph using \texttt{networkx.DiGraph}, where node attributes capture the type and textual content of the original AST element. Unique identifiers are generated using node metadata such as kind, line, and column information. Parent-child relationships in the AST are preserved as directed edges labeled \texttt{AST\_CHILD}, ensuring that the hierarchical program structure is retained. The resulting graphs are serialised in GraphML format using \texttt{networkx.write\_graphml}, allowing interoperability and further analysis. This stage captures the structural backbone of programs in a uniform and language-aware representation.

\begin{figure}[t]
    \centering
    \includegraphics[width=0.98\columnwidth,keepaspectratio]{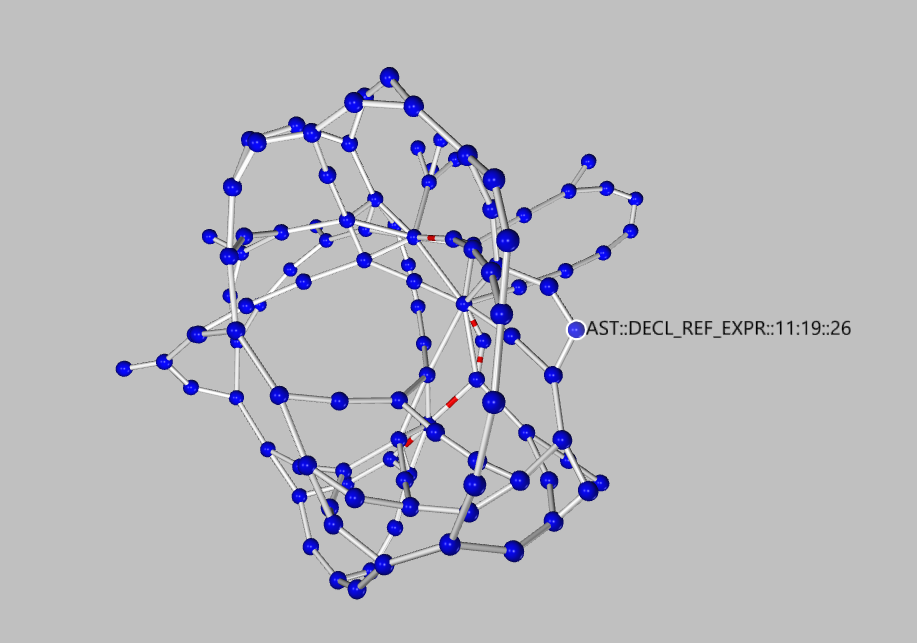}
    \caption{Configuration of node in generated GraphML file for ksmallest.c}
    \label{fig:node_edges}
\end{figure}

\paragraph{Generated GraphML Files:} The generated GraphML representation encodes the program structure as a directed, labelled graph in which each node corresponds to a syntactic construct derived from the program’s abstract syntax tree (AST). GraphML representation of an example node is as follows:
\small
\begin{verbatim}
<node id="AST::FUNCTION_DECL::5:5::0">
      <data key="d4">FUNCTION_DECL</data>
      <data key="d5">partition</data>
      <data key="d6">partition</data>
      <data key="d9">int (int *, int, int)</data>
      <data key="d7">5</data>
      <data key="d8">5</data>
      <data key="d10">partition</data>
    </node>
    <node id="AST::PARM_DECL::5:19::1">
      <data key="d4">PARM_DECL</data>
      <data key="d5">arr</data>
      <data key="d6">arr</data>
      <data key="d9">int[]</data>
      <data key="d7">5</data>
      <data key="d8">19</data>
      <data key="d10">partition</data>
      <data key="d11">[1, 1, 1, 1]</data>
    </node>
\end{verbatim}
\normalsize
Figure \ref{fig:node_edges} depicts the structure of a single node. Each \texttt{<node>} element is uniquely identified by an \texttt{id} attribute that typically combines the node type, source location (e.g., line and column), and an internal identifier to ensure uniqueness. The semantic role of a node is captured \texttt{<data>} elements: the key \texttt{d0} denotes the syntactic category (e.g., \texttt{DECL\_STMT}, \texttt{VAR\_DECL}, \texttt{BINARY\_OPERATOR}), while \texttt{d1} stores an associated label such as a variable name (e.g., \texttt{i}, \texttt{low}) or repeats the operator/type when no explicit identifier exists. For instance, a declaration statement node (\texttt{DECL\_STMT}) is linked to a variable declaration node (\texttt{VAR\_DECL}) representing \texttt{i}, while expression nodes such as \texttt{BINARY\_OPERATOR} and \texttt{DECL\_REF\_EXPR} capture the structure of expressions involving program variables. This hierarchical organisation, complemented by edges representing parent–child relationships, enables the graph to faithfully model both control and data-relevant syntactic constructs of the original program. 

\begin{figure}[t]
    \centering
    \includegraphics[width=0.9\columnwidth,keepaspectratio]{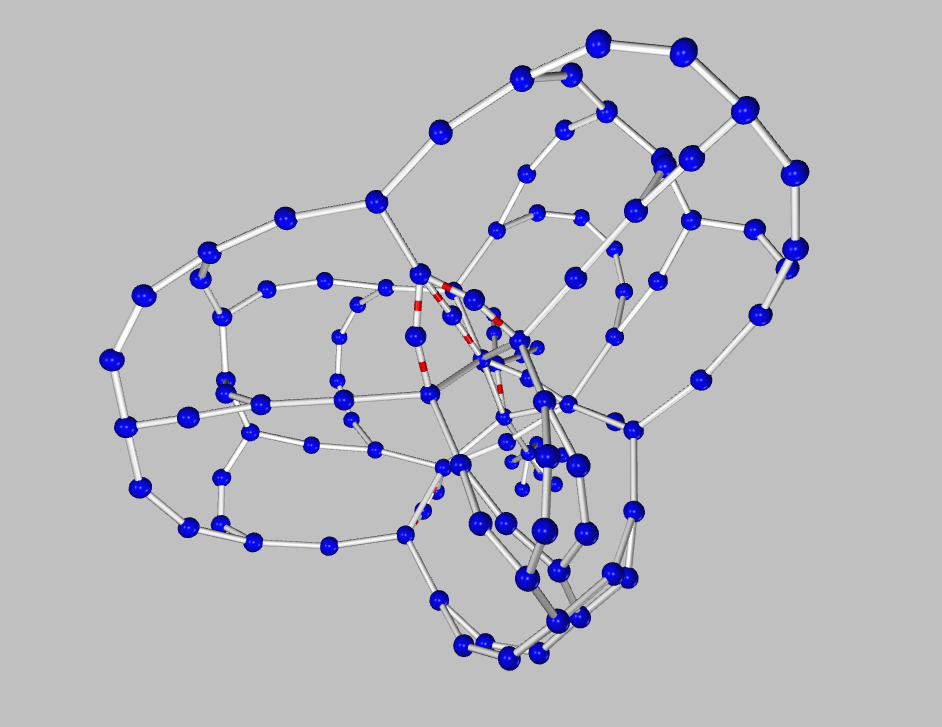}
    \caption{Graphs constructed for ACSL annotated file merge.c}
    \label{fig:merge-acsl}
\end{figure}

\begin{figure}[t]
    \centering
    \includegraphics[width=0.9\columnwidth,keepaspectratio]{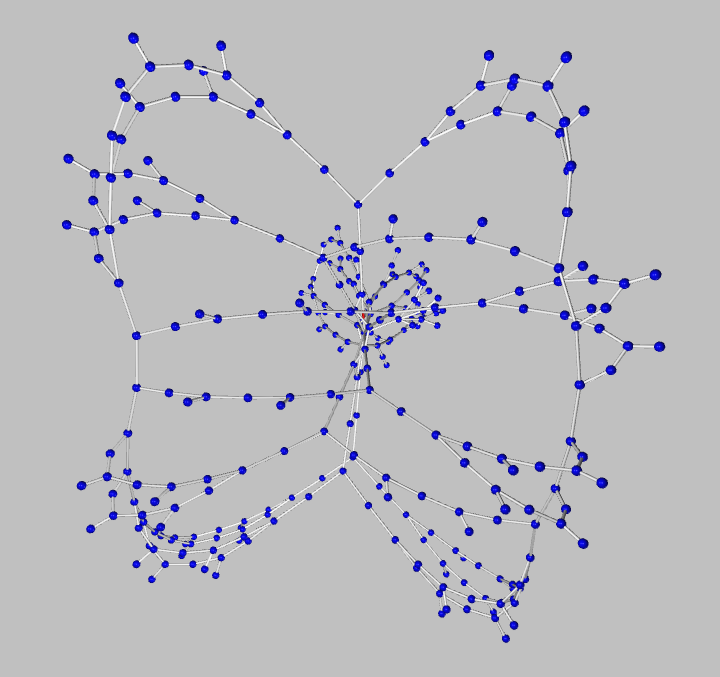}
    \caption{Graphs constructed for ACSL annotated file strassen.c}
    \label{fig:strassen-acsl}
\end{figure}

Semantic enrichment is achieved by transforming graph content into textual form and from that generating embeddings. Node-level textual attributes are aggregated into a single sequence using a simple traversal strategy. This text is then passed to the \texttt{SentenceTransformer} model to produce dense vector embeddings. A fallback mechanism ensures stability by assigning a zero vector when no textual content is available. The embeddings are converted into standard Python float representations to avoid datatype inconsistencies and stored in JSON format. This step introduces semantic information that complements the structural graph, enabling comparisons beyond syntactic similarity. Figure \ref{fig:merge-acsl} show the graph constructed for merge function. Similar generated graph for strassen program is shown in Figure \ref{fig:strassen-acsl}.

Graph matching is performed using pairwise similarity computation over the generated embeddings. The pipeline applies cosine similarity, implemented with \texttt{numpy}, to measure the closeness between embedding vectors. All program pairs are compared and pairwise similarity scores are recorded. The results are stored as structured JSON data, enabling downstream retrieval and analysis. The overall pipeline orchestrates these steps through directory traversal using \texttt{os.walk}, ensuring scalability across datasets. This combination of AST-based graph construction, transformer-based embeddings, and numerical similarity provides a practical foundation for approximate graph matching in verification artifact reuse.  

\paragraph{Discussion on output matches.JSON file}

The similarity results captured in the \texttt{matches.json} file represent a comprehensive pairwise graph-matching output, comprising 6,670 comparisons among  distinct C source files from the ACSL dataset. Each JSON entry consists of two file paths (\texttt{file1} and \texttt{file2}) and a corresponding cosine-based similarity score derived from their graph embeddings. \texttt{matches.json} file contains these: 
\small
\begin{verbatim}
  {
    "file1": "correct/basic/binarysearch.c",
    "file2": "correct/basic/duplicate.c",
    "similarity": 0.8893139121554299
  },
  {
    "file1": "correct/basic/binarysearch.c",
    "file2": "correct/basic/gcd.c",
    "similarity": 0.9104821182881452
  },
  {
    "file1": "correct/basic/binarysearch.c",
    "file2": "correct/basic/ksmallest.c",
    "similarity": 0.8610674818659505
  }, and so on.
\end{verbatim}
\normalsize

The similarity values range from 0.5576 to approximately 1.0000, with a mean of 0.8082 and a median of 0.8160. The distribution shows that only 9 pairs (0.13\%) fall within the 0.35--0.60 interval, indicating relatively low similarity. A further 2,795 pairs (41.90\%) exhibit moderate similarity in the 0.60--0.80 range, suggesting partial correspondence between their graph representations. Most comparisons, comprising 3,765 pairs (56.45\%), fall within the 0.80--0.95 range, indicating relatively high similarity. Additionally, 101 pairs (1.51\%) achieve scores of 0.95 or above, representing particularly strong embedding similarity. These results show that the graph embeddings capture substantial similarity across the dataset, including between different implementations and variants of C programs. The relatively high proportion of scores above 0.80 also suggests that the generated representations retain common structural and semantic characteristics across many of the compared programs.

A particularly important aspect of this output format is its global comparability, where a single reference file (e.g., binarysearch.c) is evaluated against all other programs in the dataset, producing a ranked similarity distribution that reflects both near-duplicates and functionally related implementations. The JSON structure thus serves not only as a storage format but also as an analytical artifact for downstream tasks such as plagiarism detection, code retrieval, and semantic clustering.

Finally, the distribution of similarity scores highlights the discriminative capability of the underlying graph embedding model: low scores consistently correspond to semantically divergent programs, while high scores correctly surface algorithmic equivalence even across stylistically different implementations. Intermediate values capture partial structural overlap, such as shared control-flow constructs or similar loop nesting patterns, which are common in algorithmic variations like sorting, searching, or array manipulation. Collectively, this similarity matrix forms a weighted relational map over the dataset, enabling both qualitative inspection of program relationships and quantitative evaluation of structural similarity across the ACSL corpus.

\section{Conclusion}
\label{sec:conclusion}

This paper presented a framework for graph construction and matching
of C programs with ACSL specifications. The automated pipeline
transforms source programs and annotations into typed, attributed
graphs that preserve control flow, data usage, and specification
constructs. The results demonstrate that graph structures can be
systematically constructed while retaining relevant syntactic and
semantic information.

A key contribution is the integration of specification-aware graph
construction with embedding-based representations. By incorporating
ACSL contracts into graph structures and combining them with
SentenceTransformer embeddings, the approach captures both program
behaviour and intended correctness properties. This enables
similarity assessment beyond surface syntax by jointly considering
structural alignment and specification intent.

The proposed framework provides a practical basis for verification
artifact reuse through graph representations. Future work will
investigate approximate graph matching and semantic alignment by
combining structural constraints with learned representations,
advancing automated and reusable verification workflows.

\subsection{Discussion}
\label{subsec:discussion}

While the proposed pipeline demonstrates the feasibility of
constructing and matching graph-based representations of C programs
with ACSL specifications, several limitations remain. First, the
transformation stages rely heavily on rule-based and regex-driven
extraction rather than full semantic parsing. This design choice
improves scalability and simplicity but can introduce brittleness
when encountering complex or non-standard code patterns. As a result,
certain edge cases in control flow or deeply nested constructs may
not be accurately captured in the graph representation. Second, the
quality of semantic matching is strongly dependent on the
SentenceTransformer embedding model. Although it provides useful
general-purpose representations, it is not specifically trained for
formal verification artifacts or specification-heavy code. This can
lead to reduced sensitivity in distinguishing fine-grained semantic
differences, particularly when two programs share similar structure
but differ in specification intent. Additionally, cosine similarity
over global embeddings may oversimplify richer structural
relationships encoded in graphs.

From a practical perspective, we also observed that ACSL
specification injection improves expressiveness but introduces
heterogeneity in representation density across datasets. This affects
comparability and may bias matching toward specification-rich files.
Furthermore, the pipeline assumes consistent formatting across
generated datasets, which may not always hold in real-world
codebases. These observations highlight the need for more robust
parsing mechanisms and domain-adapted embedding models.

Despite these limitations, several important lessons were learned.
A key insight is that separating structural graph construction from
semantic embedding significantly improves modularity and
extensibility of the pipeline. Another lesson is that even
lightweight, rule-based specification extraction can substantially
enhance downstream matching performance when combined with neural
representations. Finally, the experiments reinforce the importance
of integrating symbolic structure (graphs) with learned
representations, as neither approach alone is sufficient for
reliable matching of C verification artifacts. These findings
provide a foundation for future work on more precise,
semantics-aware graph learning frameworks for program verification.

\section*{Use of AI-Assisted Tools}

We acknowledge the use of the free version of ChatGPT (GPT-5.2) as a supplementary tool 
solely for improving textual clarity and coherence, and assisting with 
Python scripting. All AI-generated suggestions and outputs were reviewed, revised where 
appropriate, and validated by the authors, who take full responsibility for the accuracy 
and integrity of the paper.

\section*{Acknowledgement}
Anonymised acknowledgment for the review process.

\balance
\bibliographystyle{IEEEtran}
\bibliography{LLM4Code2027Bib}

\end{document}